\RequirePackage{iftex}
\ifpdftex\pdfoutput=1\fi
\documentclass[
 reprint,
 superscriptaddress,
 nofootinbib,
 amsmath,amssymb,
 aps,prl
]{revtex4-2}

\usepackage{graphicx}
\usepackage{bm}
\usepackage{xcolor}
\usepackage{hyperref}

\newcommand{\mnras}{Mon. Not. R. Astron. Soc.}

\newcommand{\apjl}{Astrophys. J. Lett.}

\newcommand{\aapr}{Astron. Astrophys. Rev.}
\newcommand{\jcap}{J. Cosmol. Astropart. Phys.}
\newcommand{\pasj}{Publ. Astron. Soc. Jpn.}

\newcommand{\Mirr}{M_{\rm irr}}
\newcommand{\Erad}{E_{\rm rad}}
\newcommand{\Erot}{E_{\rm rot}}
\newcommand{\ahat}{\hat a}

\begin{document}

\title{Radiated versus stored energy in black hole growth}

\author{S.-R. Zhang\,\href{https://orcid.org/0000-0003-0368-384X}{\includegraphics[width=0.8em]{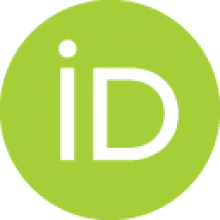}}}
\email{shurui.zhang@icranet.org}
\affiliation{ICRANet, Piazza della Repubblica 10, I-65122 Pescara, Italy}

\begin{abstract}
Black-hole (BH) accretion and mergers drive BH growth and power the most energetic phenomena in the universe, yet how much of the energy is retained as transformable rotational energy remains unclear. Using the irreducible mass to split a Kerr BH into an irreducible part and a transformable rotational reservoir, we trace the evolution of each energy channel and compare the radiated and stored energies across different growth processes. We find a general yet nontrivial energy relation: across most of the astrophysically relevant parameter space, BH growth builds a rotational reservoir larger than the energy it directly radiates. Observationally, this relation is satisfied by all 273 binary BH mergers with well-constrained source parameters in the LIGO--Virgo--KAGRA catalogs from GWTC-1 through GWTC-5.0. This result clarifies how energy is supplied and transferred in extreme environments, places studies of energy extraction from BHs on a firmer astrophysical footing, and connects BH mechanics, growth, and energy extraction.
\end{abstract}

\date{\today}
\maketitle

\section{Introduction}
Energy extraction from Kerr black holes (BHs) is widely believed to power the most energetic phenomena in astrophysics, including the launching of relativistic jets \cite{1977MNRAS.179..433B} and the acceleration of high-energy particles \cite{2000PhRvL..85..912L,2011ApJ...730..123L}. Extracting the rotational energy of a BH, however, requires more than a suitable configuration of its external environment—an ordered large-scale magnetic field threading the horizon in the Blandford–Znajek (BZ) mechanism \cite{1977MNRAS.179..433B,2004MNRAS.350..427K}, or a particle that decays with a mass deficit, sending one fragment onto a negative-energy orbit within the ergosphere in the Penrose process \cite{1969NCimR...1..252P,1971NPhS..229..177P,wald1974energy,2026arXiv260500114Z}. It also requires that the BH itself be spinning, i.e., that an energy reservoir exists to be tapped in the first place.

BH accretion and mergers are the primary channels for BH growth over cosmic time \cite{2002MNRAS.335..965Y,2010A&ARv..18..279V,2012Sci...337..544V}. Besides increasing the BH mass, both processes also ``recharge'' the rotational energy reservoir by depositing angular momentum onto the hole \cite{1970Natur.226...64B,1974ApJ...191..507T,2003ApJ...585L.101H,2008ApJ...684..822B}.
At the same time, BH accretion and mergers are associated with ubiquitous energetic astrophysical events, from X-ray binaries\cite{1972Natur.235...37W,1972Natur.235..271B} and AGNs\cite{1969Natur.223..690L} to transient sources such as TDEs\cite{1988Natur.333..523R}, and gravitational-wave (GW) events \cite{2016PhRvL.116f1102A}. In other words, in addition to recharging the BH's rotational energy reservoir, these processes themselves release a large amount of energy.

It is therefore natural to ask a basic question: how is the energy budget partitioned (i.e., the energy bookkeeping) during BH accretion and mergers? That is, how does the energy released directly as electromagnetic (EM) radiation and/or GWs compare with the fraction stored in the BH's rotational reservoir, which remains potentially extractable? Answering this question would connect the three main energetic astrophysical processes associated with BHs, namely accretion, binary mergers, and energy extraction, and provide a unified view of BH energy transfer. However, the transfer of mass–energy and angular momentum in strong-field environments remains a central question in astrophysics. In a strong gravitational field, mass–energy and angular momentum are highly coupled, so that the ``rotational'' part of a BH's energy is not unambiguously defined and cannot be expressed as a simple linear function of the square root of angular momentum. This directly leads to the fact that, despite more than 50 years of studies on BH accretion (e.g., \cite{1970Natur.226...64B,1974ApJ...191..507T,1972ApJ...178..347B,2022PhRvL.129p1101M}) and mergers (e.g., \cite{1971PhRvL..26.1344H,2017PhRvD..95f4024J}), their comprehensive mass-energy budget has not yet been clearly clarified.

In this Letter, we address this problem quantitatively based on the classical concept of the irreducible mass \cite{1970PhRvL..25.1596C,1971PhRvD...4.3552C} and the transformable energy derived from it \cite{2024CQGra..41m5019Z}. The irreducible mass divides a Kerr BH into a rotating and a nonrotating part, and the transformable energy represents the rotational part of the mass–energy. By tracing the evolution of the irreducible mass during BH growth, we connect BH mechanics (thermodynamics) with the BH energy budget to establish a framework for energy bookkeeping and obtain a general yet nontrivial conclusion: from accretion to binary mergers, over most of the astrophysically relevant parameter space, the extractable energy stored in the BH exceeds the energy radiated through GWs and EM emission. 

\section{Irreducible-mass and transformable energy}
From its inception, the concept of irreducible mass has been closely linked to the direction of BH evolution and the mass--energy of BHs.
During energy extraction processes---specifically, the Penrose process \cite{1969NCimR...1..252P,1971NPhS..229..177P}---the mass and angular momentum of a Kerr BH \cite{1963PhRvL..11..237K} both decrease. This indicates that neither mass nor angular momentum can serve as quantities characterizing the evolutionary direction of dynamics in a BH system. By studying the geodesics corresponding to the minimum-energy state of particles and applying the laws of conservation of energy and angular momentum to the assimilation of a particle by a Kerr BH, the BH mass--energy formula and the integration constant $M_{\rm irr}$, i.e., the irreducible mass, were obtained \cite{1970PhRvL..25.1596C}
\begin{equation}
    M^2=\Mirr^2+\frac{J^2}{4\Mirr^2},\qquad
    \Mirr^2=\frac{1}{2}Mr_+ ,
    \label{eq:Mbh}
\end{equation}
where \(r_+=M+\sqrt{M^2-a^2}\) is the radius of the outer event horizon, with \(M\) and \(a=J/M\) being the BH mass and angular momentum per unit mass, respectively. 

The fact that $M_{\rm irr}$ is an integral constant implies that when a particle falls into a BH along a bundle of geodesics corresponding to the minimum energy state, $M_{\rm irr}$ remains unchanged. This bundle of geodesics lies precisely on the event horizon, with no radial momentum and moving in a direction counter to the spin \cite{Misner:1973prb}. Any particle falling into the BH along geodesics other than those corresponding to the minimum energy state will increase the BH's irreducible mass, including those following the geodesics associated with normal accreting particles. Thus, irreducible mass serves as a quantity characterizing the arrow of time in BH dynamics, namely reflecting the reversibility of the dynamical process. The irreducible mass is further related to the surface area ($A$) \cite{1971PhRvL..26.1344H} and entropy ($S$) \cite{1973PhRvD...7.2333B} of a BH (i.e., $M_{\rm irr}^2 \propto A \propto S$); all these three quantities (the irreducible mass, the surface area, and the entropy) always increase in a single BH system in classical general relativity, and the latter two do not decrease even during a binary merger. This is essentially the second law of BH mechanics \cite{1973CMaPh..31..161B}.

Like mass and spin, the irreducible mass is a fundamental physical quantity that can fully describe a Kerr BH when combined with one of the other two parameters; mathematically, these descriptions are equivalent. But in some cases, using the irreducible mass to describe a BH is more convenient and physically meaningful, such as in studies of BH energy extraction processes and their feedback on the BH itself \cite{2024CQGra..41m5019Z,2025PhRvL.134h1403R,2025PhRvR...7a3203R}. This is not only because the irreducible mass never decreases, but also because the irreducible mass has the same dimension as mass and is therefore straightforwardly related to the total energy that can be extracted from a BH. Actually, the transformable part of the energy \cite{2024CQGra..41m5019Z}, also called the rotational energy \cite{camenzind2007compact} or extractable energy\cite{2019ApJ...886...82R}, of a Kerr BH serves as an energy reservoir, which is defined as 
\begin{equation}
    \Erot\equiv M-\Mirr .
    \label{eq:Erotdef}
\end{equation}
This is actually the maximum possible energy that can be extracted, i.e., through a reversible process.

The change in the rotational (transformable) energy therefore depends linearly on both the change in the BH mass and the change in the irreducible mass. 
During energy extraction, the BH mass decreases while the irreducible mass inevitably increases, and these two effects act together synergistically to reduce the rotational energy. Consequently, the amount of energy that can actually be extracted from a BH is smaller than that previously predicted under the implicit assumption that the irreducible mass remains unchanged (e.g., \cite{2000ApJ...540L..17L,2019Univ....5..125T}). 
Moreover, the quantitative evolution of both the irreducible mass and the rotational energy during the ballistic Penrose process has been given \cite{2024CQGra..41m5019Z,2025PhRvR...7a3203R}. This marked the establishment of a framework for describing the evolution of the BH energy reservoir during energy extraction, which has been extended to metrics beyond the Kerr metric (e.g., \cite{2026PhRvD.113f1501H,2026EPJC...86..404W,2026arXiv260630969A,2026arXiv260319354F}). Naturally, the opposite process, namely the replenishment of the energy reservoir through accretion and mergers, which should be addressed in the similar way. This allows us to understand how the BH energy reservoir evolves during the replenishment process and to compare it with the energy directly radiated away.

\section{Energy bookkeeping for black-hole accretion}
\begin{figure}[t]
    \centering
    \includegraphics[width=\linewidth,clip]{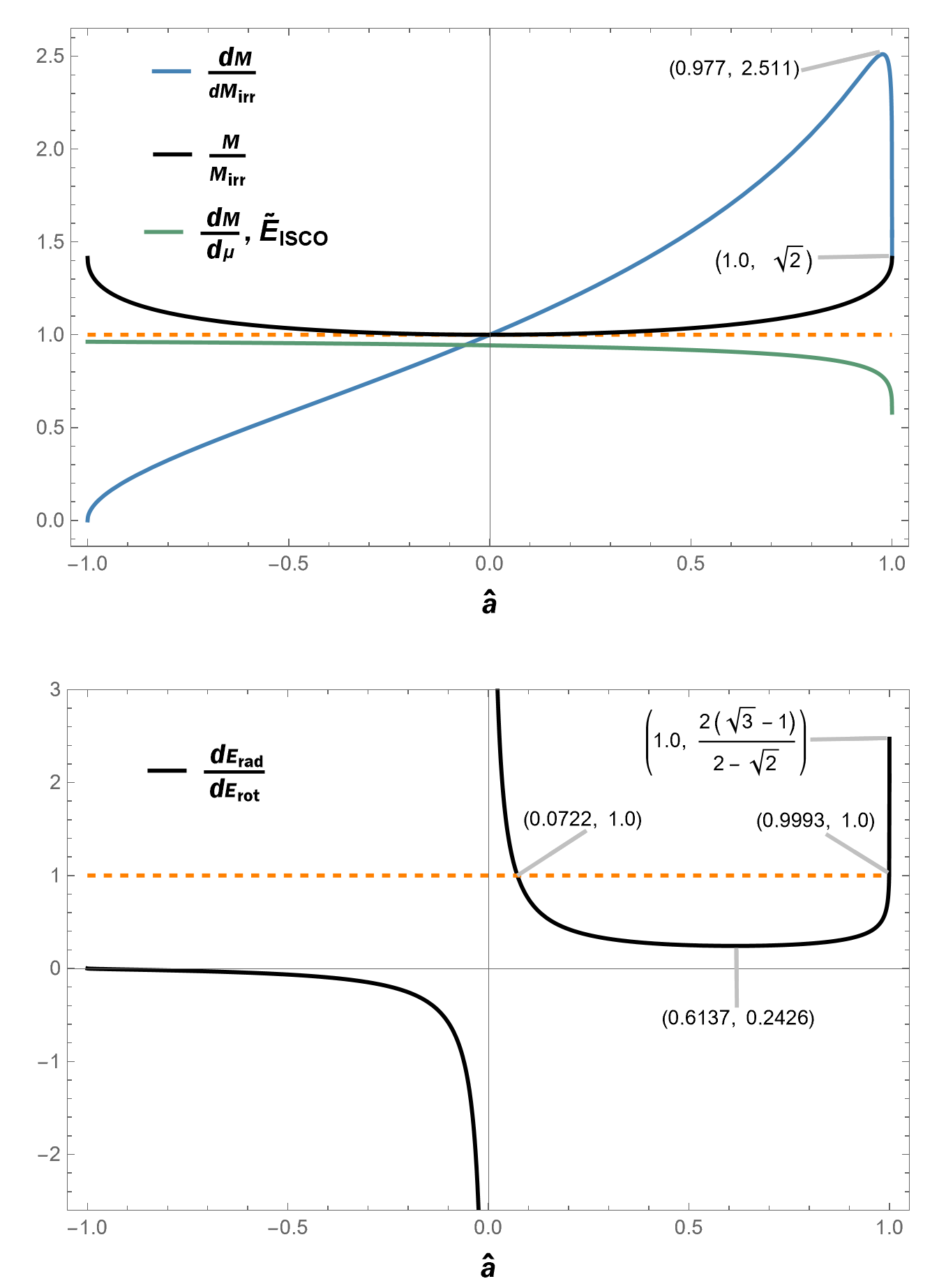}
    \caption{Irreducible-mass diagnostic and energy bookkeeping for conservative ISCO accretion. Upper panel: comparison of \(M/\Mirr\) with \(\mathrm{d}M/\mathrm{d}\Mirr\); Their prograde intersection at \(\hat{a}=1\) corresponds to the self-similar evolution at extremality. Additionally, $\tilde E_{\rm ISCO}$, representing the ratio between the change in BH mass and the accreted rest mass, is shown. Lower panel: radiated energy divided by the increase of rotational energy. For prograde accretion, \(\mathrm{d}\Erad/\mathrm{d}\Erot<1\) throughout \(0.0722<\ahat<0.9993\).}
    \label{fig:MMirrdMdMirr}
\end{figure}
According to the mass--energy formula for a Kerr BH, Eq.~(\ref{eq:Mbh}), the infinitesimal change in the square of the irreducible mass is given by
\begin{equation}\label{eq:dMirr}
        {\rm d} M_{\rm irr}^2 = \frac{M r_+}{\sqrt{M^2-a^2}}({\rm d} M - \Omega_+ {\rm d} J),
\end{equation}
where $\Omega_+ = a/(2Mr_+)$ is the angular velocity of the BH horizon. This is also known as the first law of BH mechanics.

Let us assume the BH captures a particle of mass ${\rm d}\mu$, with energy $E \ll M$ and angular momentum $L \ll J$. Therefore, the BH mass and angular momentum change as ${\rm d} M = E$ and ${\rm d} J = L$, then Eq.~(\ref{eq:dMirr}) tells that the irreducible mass changes by
\begin{equation}\label{eq:dMirrELparticle}
        {\rm d} M_{\rm irr}^2 = \frac{M r_+}{\sqrt{M^2-a^2}}(E - \Omega_+ L).
\end{equation}
For time-like trajectories, $E\geq\Omega_+ L$, which implies ${\rm d} M_{\rm irr}^2 \geq 0$, as expected from Hawking's BH area increase theorem \cite{1971PhRvL..26.1344H} and Christodoulou-Ruffini irreversible transformations\cite{1970PhRvL..25.1596C,1971PhRvD...4.3552C}. It is clear that in the present case of a single BH, the increase of $M_{\rm irr}^2$ also implies the increase of $M_{\rm irr}$:
\begin{equation}\label{eq:dMirrEL2}
        {\rm d} M_{\rm irr} = \sqrt{\frac{\hat r_+}{2}}\frac{(E - \Omega_+ L)}{\sqrt{1-\hat a^2}} \geq 0,
\end{equation}
where the dimensionless spin $\hat a \equiv a/M$ and horizon $\hat r_+ = r_+/M$ have been introduced, and Eq.~(\ref{eq:Mbh}) has been used.

For conservative accretion from the innermost stable circular orbit (ISCO), namely assuming no energy or angular momentum losses from the ISCO to the BH, one substitutes the standard Kerr ISCO energy ($E_{\rm ISCO}$) and angular momentum ($L_{\rm ISCO}$)~\cite{1971ESRSP..52...45R,1972ApJ...178..347B,2022PhRvL.129p1101M} into Eq.~\eqref{eq:dMirrEL2}, and the change in the BH irreducible mass during the accretion process is obtained, as shown in the upper panel of Figure~\ref{fig:MMirrdMdMirr}. $\frac{{\rm d}M}{{\rm d}M_{\rm irr}}$ is a non-monotonic function of $\hat{a}$: it first increases, reaches a maximum near the extremal spin value ($\hat{a}\simeq0.977$), and then decreases sharply, eventually coinciding with $\frac{M}{M_{\rm irr}}$ at $\hat{a}=1$. Consequently, in the conservative limit, an accreting Kerr BH reaches \(\hat{a}_{\rm stable}=1\) after a finite mass increase (by less than a factor of 3) and subsequently evolves self-similarly: the dimensionless spin remains fixed at \(\hat{a}=1\), while the BH mass continues to grow as long as accretion proceeds through the ISCO.

Based on the irreducible-mass diagnostic, more importantly, energy bookkeeping during accretion can be investigated. If \(\mathrm{d}\mu\) is the accreted rest mass, then \(\mathrm{d}M=\tilde E_{\rm ISCO}\mathrm{d}\mu\). Here the dimensionless ISCO energy, $\tilde E_{\rm ISCO}=E_{\rm ISCO}/\mathrm{d}\mu$, is also shown in the upper panel of Figure~\ref{fig:MMirrdMdMirr}, and $\mathrm{d}\mu-\mathrm{d}M$ corresponds to the standard expression for the energy radiated as matter spirals in from infinity to the ISCO through accretion. While the change in rotational-energy storage,
\begin{equation}
    \mathrm{d}\Erot = \mathrm{d}M-\mathrm{d}\Mirr ,
    \label{eq:dErot}
\end{equation}
follows directly by differentiating Eq.~(\ref{eq:Erotdef}). Thus, accretion provides a bookkeeping of the rest-mass energy by partitioning it into three distinct channels,
\begin{align}\label{eq:EradErot}
\mathrm{d}\mu =
\underbrace{(\mathrm{d}\mu-\mathrm{d}M)}_{\mathrm{d}E_{\rm rad}}
+\underbrace{(\mathrm{d}M-\mathrm{d}M_{\rm irr})}_{\mathrm{d}E_{\rm rot}}
+\underbrace{\mathrm{d}M_{\rm irr}}_{\text{irreversible}}.
\end{align}
In units of the rest mass, the first term in the above equation, $\mathrm{d}\Erad/\mathrm{d}\mu = 1 - \tilde{E}_{\mathrm{ISCO}}$, is the well-known radiative efficiency of accretion and measures the energy released promptly. The second term, $\mathrm{d}\Erot/\mathrm{d}\mu$, which we
call the energy-storage efficiency, measures the energy banked in the rotational reservoir for deferred, and at most partial, extraction; to our knowledge it has not previously been given explicitly as a function of spin or compared with the radiative efficiency. The third term, $\mathrm{d}M_{\mathrm{irr}}/\mathrm{d}\mu$, is the fraction locked irreversibly into the hole.

Numerically, throughout the entire prograde accretion regime ($0<\hat{a}<1$), the ordering of these three mass–energy channels varies with the BH spin, and all six possible permutations are realized over different spin ranges%
. While throughout the entire retrograde accretion regime ($-1<\hat{a}<0$), $d\Erot$ is always negative; the $\mathrm{d}M_{\rm irr}$ is always larger than $\mathrm{d}E_{\rm rad}$, and even larger than the rest mass $\mathrm{d} \mu$ when $\hat{a}<-0.061$, signifying a highly irreversible process.
Specifically, the lower panel of Figure~\ref{fig:MMirrdMdMirr} shows the ratio of the radiated energy to the energy stored as rotational (transformable) energy in the BH, i.e., the ratio of the two efficiencies. For $\hat{a}<0$, $\frac{{\rm d} E_{\rm rad}}{{\rm d} E_{\rm rot}}$ is negative simply because retrograde accretion spins the BH down, leading to a decrease in its rotational energy. More interestingly, for prograde accretion, over the broad spin range $0.0722<\hat{a}<0.9993$, the radiated energy is smaller than the increase in the rotational energy. Namely, throughout the spin range typically encountered in astrophysical BHs, accretion stores rotational energy in the BH more efficiently than it releases energy through radiation.

Beyond infinitesimal accretion, the entire accretion process from an initially non-spinning BH (with mass $M_0$) to an extremal Kerr BH (with mass $M_{\rm f}$ and irreducible mass $M_{\rm irr,f}$) is also considered. Over the entire accretion process, the ratio of the radiated energy to the rotational energy stored in the BH is
\begin{equation}
\frac{E_{\rm rad}}{E_{\rm rot,f}}
=
\frac{M_0+\int_{\ahat=0}^{\ahat=1} \mathrm{d}\mu-M_{\rm f}}
{M_{\rm f}-M_{\rm irr,f}}
\approx 0.5533.
\end{equation}
This ratio is less than unity, again, the total radiated energy is smaller than the increase in the BH rotational energy.
\begin{table*}[t]
\caption{Ratio of the radiated energy to the increase in rotational energy, $dE_{\rm rad}/dE_{\rm rot}$, for different black hole spin parameters in the conservative accretion model and the HDS approximation for EMRIs with different mass ratios. }
\label{tab:dEraddErot}
\begin{ruledtabular}
\begin{tabular}{lcccccc}
Case & $\hat a$ = 0.1 & $\hat a$ = 0.3 & $\hat a$ = 0.5 & $\hat a$ = 0.7 & $\hat a$ = 0.9 & $\hat a$ = 0.99\\
\colrule
Conservative
& 0.747102
& 0.319316
& 0.250443
& 0.247277
& 0.322922
& 0.602493\\

$q=10^{-5}$
& 0.747157
& 0.319345
& 0.250473
& 0.247320
& 0.323015
& 0.602601\\

$q=10^{-2}$
& 0.755862
& 0.324058
& 0.255487
& 0.254745
& 0.341903
& 0.671086\\
\end{tabular}
\end{ruledtabular}
\end{table*}

It should be noted that the above analysis is based on the idealized conservative accretion model; in realistic accretion scenarios, $\ahat=1$ cannot be attained through the accretion of a finite amount of rest mass, as required by the third law of BH mechanics~\cite{1973CMaPh..31..161B}. Nevertheless, it provides a well-defined framework for quantifying changes in the BH rotational energy and, therefore, serves as a useful reference for investigating energy bookkeeping under more realistic accretion models. For example, in the case of efficient thin-disk accretion, the BH spin is limited to the equilibrium value $\hat{a}_{\rm stable}=0.998$ owing to the capture of disk radiation~\cite{1974ApJ...191..507T}. For BHs with spins well below this equilibrium value, we check that the energy bookkeeping relation remains well satisfied, as in the conservative accretion case. Near the equilibrium spin, however, the situation becomes more subtle: the increase in the BH rotational energy is reduced relative to the conservative limit, while part of the emitted radiation is captured by the BH, also reducing the net radiated energy escaping to infinity. Overall, at the equilibrium spin, efficient thin-disk accretion leads to the energy radiated away exceeding the change in rotational energy; although only small spin parameter ranges hold this relation, it is still likely to occur when the equilibrium spin is reached and the BH enters the self-similar growth phase.
For the opposite energy bookkeeping relation, the parameter range shifts to $0.0722<\hat{a}<0.996$. %

We additionally examine the corrections to the energy budget of massive particles falling into the BH due to GW emission, which are relevant for EMRIs and allow us to further connect the energy bookkeeping in accretion processes with that in binary BH mergers.
Eq.~\eqref{eq:dMirrEL2} and the energy bookkeeping for EMRIs were evaluated using both the Ori-Thorne (OT) transition approximation~\cite{2000PhRvD..62l4022O} and the helicoidal-drifting-sequence (HDS) treatment~\cite{2018ARep...62..940R}, as well as the method developed for the near-extremal spin regime~\cite{2020PhRvD.101f4026B}.
In the near-extremal spin regime, GW losses prevent the BH from reaching exact extremality, following the same philosophy as Thorne's thin-disk accretion analysis~\cite{1974ApJ...191..507T}, but considering GW emission instead of photon radiation. The corresponding saturation spin is even closer to extremality than the photon-limited value \(a\simeq0.998\). The stable spin parameter is well described by the analytic formula,
\begin{equation}\label{eq:astable}
\sqrt{1-\hat{a}_{\rm stable}^2}=1.26\times q^{1.03},
\end{equation}
accurate to within $8\%$ for $q\leq0.01$. Our quantitative fits agree with the order-of-magnitude prediction $\sqrt{1-\hat{a}^2} \sim q$ for the maximum attainable spin \cite{2020CQGra..37i5013C}. 
Thus, these GW-induced corrections have only a minor impact on the energy bookkeeping when the spin is well below the equilibrium spin. As shown in Table~\ref{tab:dEraddErot}, for a wide range of BH spins in prograde EMRIs, the ratios remain close to those obtained in the conservative approximation and are all less than unity, implying that the energy radiated through EM and GW emission is smaller than the increase in the BH rotational energy. 

\section{Energy bookkeeping for binary black-hole mergers}

For binaries with comparable masses, perturbative EMRI methods are not expected to remain quantitatively accurate. However, \citet{2018JCAP...02..030R} showed that an effective-body HDS description can produce waveforms close to numerical-relativity (NR) templates when an effective spin is chosen appropriately. Nevertheless, the remnant mass in NR is systematically smaller, indicating additional radiation around and after the plunge.
We therefore employ the LALSuite \texttt{lalsimulation} IMRPhenomX 2017 fits \cite{lalsuite} to obtain the final state of binary mergers with comparable-mass components. These fits are based on the nonprecessing NR remnant fitting framework of \citet{2017PhRvD..95f4024J}, and we first focus on quasi-circular mergers of initially nonspinning BHs. The mass ratio $q=M_2/M_1$ is sampled from $0.001$ to $1.0$. Analogous to Eq.~(\ref{eq:EradErot}), the binary merger process partitions the mass--energy into the following three components:
\begin{equation} 
\begin{aligned} 
 \Erad &= M_1+M_2-M_{\rm f}, \\  E_{\rm rot,f} &= M_{\rm f}-M_{\rm irr,f}, \\ M_{\rm irr,f} &= M_{\rm f}\sqrt{\frac{1+\sqrt{1-\ahat_{\rm f}^2}}{2}} . 
\end{aligned} \label{eq:binarybudget} 
\end{equation}
In principle, $E_{\rm rad}$ can be further divided into three components: GW energy ($E_{\rm GW}$), EM radiation ($E_{\rm EM}$), and kick-induced kinetic energy ($E_{\rm k}$), i.e., $E_{\rm rad}=E_{\rm GW}+E_{\rm EM}+E_{\rm k}$. However, both EM radiation and kick-induced kinetic energy can be neglected compared with the GW energy. Therefore, hereafter, $E_{\rm GW}$ is used to represent $E_{\rm rad}$, i.e., $E_{\rm rad}\approx E_{\rm GW}$.

As shown in previous sections, within classical general relativity, the irreducible mass of a BH always increases. However, during the merger of two BHs, the sum of their irreducible masses may decrease due to the emission of GWs \cite{1973PhRvD...7.2333B}. 
Nevertheless, the surface area ($A \propto M_{\rm irr}^2$) always increases, as pointed out by Hawking, and recently the LIGO–Virgo–KAGRA (LVK) Collaboration reported a test of surface area law using GW250114 \cite{2025PhRvL.135k1403A}. We further quantitatively present the surface efficiency of quasi-circular mergers of initially Schwarzschild BHs, radiated GW energy, as well as all other resulting merger remnant properties. %
\begin{figure}
    \centering
    \includegraphics[width=\linewidth,clip]{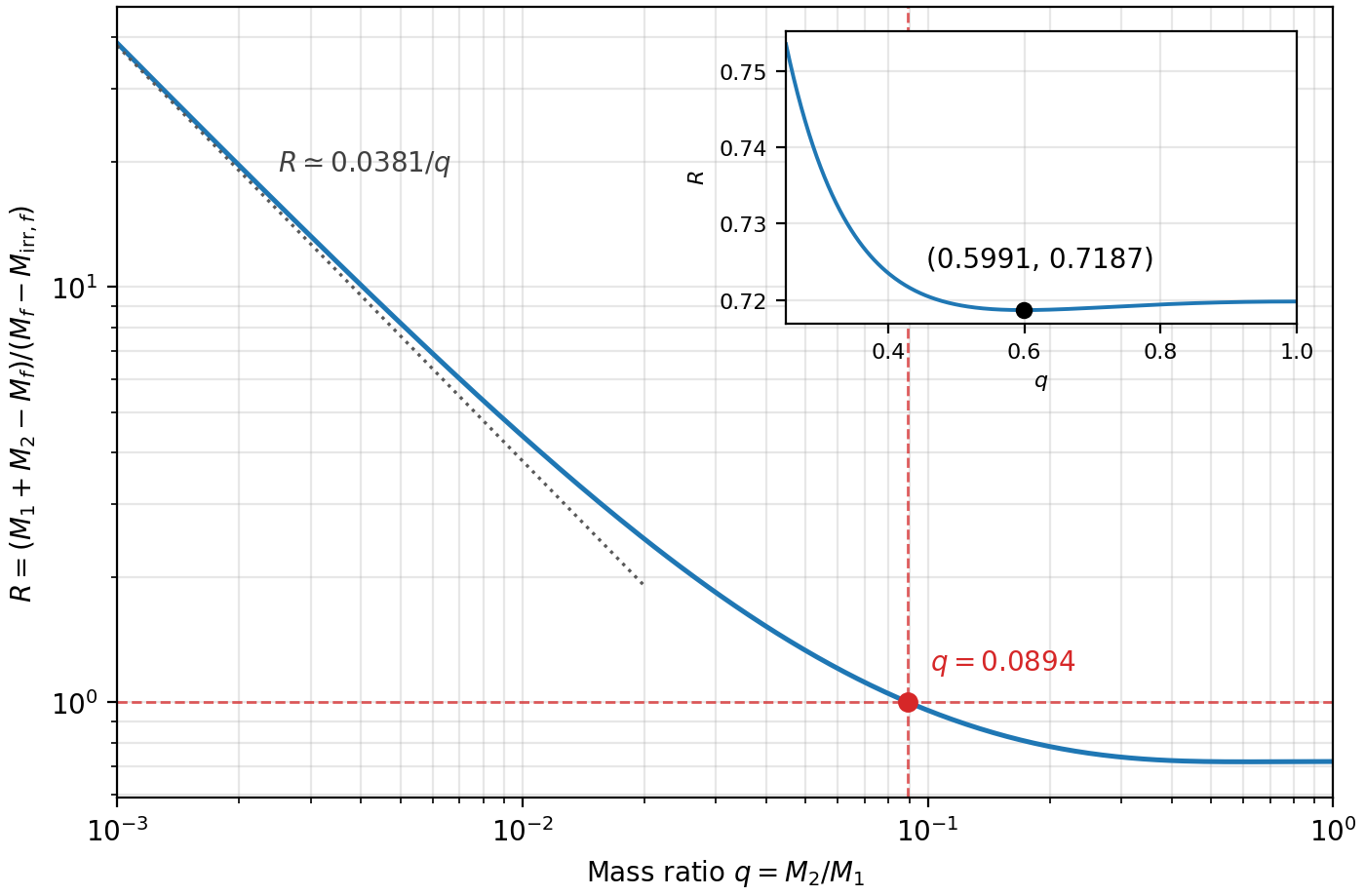}
    \caption{Ratio between the radiated energy (by GW or electromagnetic emission) and the remnant rotational energy, \((M_1+M_2-M_f)/(M_f-M_{\rm irr,f})\), as a function of mass ratio \(q=M_2/M_1\) for nonspinning quasicircular black-hole binaries. The dashed red lines mark the point where the two energies are equal, \(q\simeq0.0894\), and the dotted gray line shows the small-mass-ratio asymptotic behavior \(R\simeq0.0381/q\). The inset zooms in on the range \(0.25<q<1\) using linear-scale axes, and the minimum occurs at \(q \simeq 0.5991\) (the black dot).}
    \label{fig:GWRotation}
\end{figure}

These cases with comparable-mass components show that although GW emission takes away a substantial amount of energy, the rotational energy remaining in the remnant is even larger, as shown in Figure~\ref{fig:GWRotation}. Specifically, for \(q \gtrsim0.0894\), \(\Erad/E_{\rm rot,f}<1\): more energy remains in the rotational reservoir of the final BH than is carried away by radiation. %
While for smaller mass ratios, the emitted energy (by GW or EM emission) is larger than the stored rotational energy, and the ratio of the two scales as $\propto q^{-1}$ in the small-$q$ limit, tending toward the Schwarzschild BH accretion limit (i.e., infinity, as shown in the lower panel of Figure \ref{fig:MMirrdMdMirr}). 

We also explore the parameter space of more general binary BH mergers, including orbital eccentricities and different spin configurations%
. For eccentric mergers, a dataset of numerical-relativity simulations~\cite{2026arXiv260610104F, 2022PhRvD.105l4010H, 2017CQGra..34v4001H} is used. In particular, the subset of equal-mass, nonspinning binary BH mergers is employed, consisting of 128 simulations spanning eccentricities from $e=0$ to $e=1$. The eccentricity $e$ is defined at the initial coordinate separation, which ranges from $5.6 M$ to $35 M$. The remnant properties depend not only on $e$ but also sensitively on the orbital phase at plunge. %
Consequently, even binaries with nearly identical eccentricities can exhibit markedly different ratios of GW energy radiated to remnant rotational energy. Nevertheless, for all examples in the dataset with $e<0.9$, the rotational energy stored in the remnant BH exceeds the energy radiated in GWs. For $e>0.9$, however, the remnant rotational energy decreases and becomes smaller than the radiated energy. The latter can be understood from an extreme case: the head-on collision ($e=1.0$) of two Schwarzschild BHs, which produces a nonspinning remnant with no rotational energy despite emitting GWs \cite{1993PhRvL..71.2851A}.

For spinning binaries, we obtain the remnant mass and spin from the \texttt{NRSur7dq4Remnant} surrogate implemented in \texttt{surfinBH}
\cite{2019PhRvR...1c3015V,2019PhRvL.122a1101V}, restricting the component spins to $|\hat{\boldsymbol{a}}_{1,2}|\leq 0.8$, thereby avoiding extrapolation beyond the model's calibration domain while still providing sufficient coverage to track energy bookkeeping trends. %
In the case of spinning binaries, a distinction should be made between the \textit{rotational energy of the remnant} BH and the \textit{net rotational energy gain} through the merger; these two quantities coincide only when both progenitor BHs are nonspinning. Considering the rotational energy of the remnant, for a mass ratio of $M_2/M_1=1.0$, for example, except for high-spin ($\hat{a}\gtrsim0.5$) binaries with both spins antialigned with the orbital angular momentum, all other cases satisfy the relation that the stored rotational energy exceeds the radiated energy. We also checked this relation with the 273 binary BH mergers that have well-constrained source parameters in the LVK catalogs from GWTC-1 through GWTC-5.0 \cite{2019PhRvX...9c1040A,2024PhRvD.109b2001A,2023PhRvX..13d1039A,2026ApJ..1004L..22A,2026arXiv260527225T}, using their public posterior samples \cite{MyResource2026}%
. Remarkably, all of them satisfy this relation: the remnant rotational energy exceeds the GW energy radiated.

When considering the net rotational energy gain, $\Delta E_{\rm rot}$, defined as the difference between the rotational energy of the remnant and the total rotational energy of the initial BHs, the situation becomes more intricate. $\Delta E_{\rm rot}$ can be either larger or smaller than the radiated energy $E_{\rm rad}$, and the total rotational energy can even decrease during the merger ($\Delta E_{\rm rot}<0$). Typically, binary BHs with low-to-moderate spins experience a net increase in rotational energy. A condition of $\Delta E_{\rm rot}>E_{\rm rad}$ generally requires binaries with initially small spins ($\hat{a}\lesssim 0.2$). Observationally, however, constraining the net rotational energy gain remains challenging because BH spin is a ``short-range force'',
so the inspiral GW signal provides only weak constraints on the component spins of the progenitor BHs. To date, only a small number of exceptional cases have yielded informative constraints on the component spins, either via unusually extreme spin values (e.g. GW231123 \cite{2025ApJ...993L..25A}, though subject to substantial waveform-systematic uncertainty) or exceptionally high SNR (e.g. GW250114 \cite{2025PhRvL.135k1403A}, whose SNR of 80 yields a tight upper limit $\hat{a}_{1,2}\leq0.26$). For GW231123, $E_{\rm rad}/\Delta E_{\rm rot}<0$, indicating a net reduction in the total rotational energy during the merger. In contrast, GW250114 satisfies not only $E_{\rm rad}/E_{\rm rot,f}<1$ but also $E_{\rm rad}/\Delta E_{\rm rot}<1$, providing a clear case in which the net increase in rotational energy exceeds the GW energy radiated during the merger.

\section{Conclusions}
In this Letter, the long-standing but still unresolved issue of energy bookkeeping during BH growth is identified and clarified. By tracing the evolution of the mass and irreducible mass, we related them to the change in transformable (rotational) energy deposited into the BH and further compared this energy with that directly radiated as EM and/or GW emission. 
This analysis revealed the following main results:
(i) For prograde conservative ISCO accretion, a BH stores more energy in its rotational reservoir than it radiates over the broad spin range $0.0722<\hat a<0.9993$.
(ii) Radiative (photon or GW) corrections to conservative accretion generate the near-extremal saturation spin, and the energy bookkeeping relation still holds up to slightly below the saturation spin.
(iii) For nonspinning, quasi-circular binary BH mergers, numerical-relativity fits likewise show that $E_{\rm rot,f}>\Erad$ for $q\gtrsim0.0894$. The relation—stored rotational energy exceeding radiated energy—also holds across most of the eccentricities ($e\lesssim0.9$) and spin configurations investigated. 
(iv) Remarkably, all 273 binary BH mergers with well-constrained source parameters in the LVK catalogs GWTC-1 through GWTC-5.0---including GW250114 \cite{2025PhRvL.135k1403A}, whose near-negligible initial spins further yield a net rotational-energy gain exceeding the radiated energy---satisfy this relation.
For further elaboration, see \citet{ZhangRodriguezRuiz2026}.

The conclusion that the stored rotational energy is larger than the radiated energy is not trivial or obvious, since it does not hold for all parameter ranges. However, this conclusion is quite general; it holds in most astrophysically relevant parameter ranges. 
This implies that a vast energy reservoir is built up through accretion and binary mergers, which may subsequently be available for energy extraction processes, such as the Penrose process and related electromagnetic mechanisms, although not all the rotational (transformable) energy can be extracted due to the further increase of the irreducible mass during these processes \cite{2024CQGra..41m5019Z,2025PhRvL.134h1403R,2025PhRvR...7a3203R}. %
Our results thus connect accretion, binary mergers, and energy extraction in terms of BH energy transfer, providing a unified framework linking Kerr BH mechanics to the BH energy budget.

Our current accretion analysis is based on a few classic models. Alternative accretion scenarios, such as advection-dominated accretion flows (ADAFs) \cite{1994ApJ...428L..13N} or magnetically arrested disks (MADs) \cite{2003PASJ...55L..69N}, predict different equilibrium (stable) spins \cite{2012MNRAS.423.3083M,2024ApJ...960...82L} and may therefore modify the long-term energy bookkeeping during continuous accretion. Inclined orbits, chaotic accretion, TDEs, thick or tilted flows, and an isotropic EMRI population would be expected to shift the budget as well. In addition, current merger analysis is based on representative binary BH configurations. Although it provides a characterization of the energy bookkeeping in mergers, a more complete quantitative understanding of the relation between the GW energy radiated and the rotational energy stored in the remnant will benefit from the progressively expanding coverage of the binary parameter space by NR simulations.

Our work can be extended in several directions. It is worth exploring the evolution of BH energy reservoirs and energy extraction over cosmic time, as well as observational methods to trace BH energy reservoirs at different redshifts. It would also be valuable to apply our framework to specific BH populations. For example, primordial BHs are expected to be born with low spins \cite{2019JCAP...05..018D}. If their subsequent growth is dominated by accretion, the released energy can substantially exceed the rotational energy stored in the BH, whereas growth through mergers leads to the opposite energy budget, with the stored rotational energy exceeding the energy radiated in GWs. Consequently, the search for high-redshift relativistic jets may provide a new avenue for constraining both the origin of the central BHs and their dominant growth channel. Finally, it would also be interesting to consider alternative central metrics beyond the Kerr BH and other forms of stored BH energy besides rotational energy, such as EM energy associated with BH charge and magnetic field. We leave these topics for future work.

\begin{acknowledgments}
We thank R. Ruffini, J. F. Rodriguez-Ruiz, J. A. Rueda and Y. Wang for helpful discussions on the topic of this work.
\end{acknowledgments}

This Letter made use of the IMRPhenomX final-mass and final-spin fits in LALSuite \texttt{lalsimulation}~\cite{lalsuite}, which are built on the nonprecessing numerical-relativity remnant framework of \citet{2017PhRvD..95f4024J}; of the numerical-relativity simulations of eccentric binary BH mergers of Refs.~\cite{2026arXiv260610104F,2022PhRvD.105l4010H,2017CQGra..34v4001H}; and of the \texttt{NRSur7dq4Remnant} surrogate as implemented in
\texttt{surfinBH}~\cite{2019PhRvR...1c3015V,2019PhRvL.122a1101V}.

This work used the parameter-estimation data released by the LIGO--Virgo--KAGRA Collaboration with the catalogs GWTC-1 through GWTC-5.0~\cite{2019PhRvX...9c1040A,2024PhRvD.109b2001A,2023PhRvX..13d1039A,2026ApJ..1004L..22A,2026arXiv260527225T}, obtained from the Gravitational Wave Open Science Center (https://gwosc.org), a service of the LIGO Scientific Collaboration, the Virgo Collaboration and KAGRA. The reprocessed data generated in this work are available at~\cite{MyResource2026}.

\bibliographystyle{apsrev4-2}
\bibliography{biblio}

\end{document}